\documentclass[aps,prb,onecolumn,superscriptaddress,nofootinbib,longbibliography]{revtex4-2}

\usepackage{amsmath,amssymb,bm}
\usepackage{graphicx}
\usepackage{xcolor}
\usepackage[colorlinks=true,linkcolor=blue!50!black,citecolor=blue!50!black,urlcolor=blue!50!black]{hyperref}

\newcommand{\gD}{\gamma_D}
\newcommand{\GT}{\gamma_{\rm TEM}}
\newcommand{\Geff}{\gamma_{\rm eff}}
\newcommand{\mJ}{mJ\,m$^{-2}$}

\begin{document}

\title{Chemical short-range order acting on dissociated dislocations:\\ strengthening, glide-plane softening and partial spacing}

\author{Tero J. M\"akinen}
\email{tero.j.makinen@aalto.fi}
\affiliation{Department of Applied Physics, Aalto University, P.O. Box 15600, 00076 Aalto, Espoo, Finland}
\author{Mikko J. Alava}
\email{mikko.alava@aalto.fi}
\affiliation{Department of Applied Physics, Aalto University, P.O. Box 15600, 00076 Aalto, Espoo, Finland}

\begin{abstract}
Chemical short-range order (SRO) in concentrated face-centered-cubic (fcc) alloys raises the energy of the stacking fault between the two Shockley partials of a dislocation, and the first dislocation that shears an ordered plane creates a diffuse antiphase boundary (DAPB), which also costs energy. The stacking-fault energy acts on both partials, the DAPB energy only on the trailing one. We carry SRO energies of CrCoNi, from first-principles calculations and from pair-interaction Monte Carlo, into a mesoscale depinning model of a dissociated dislocation with the elastic interactions of real partials, random misfit stresses and fluctuating fault energies. Within this model the mean SRO energies act in only two ways: as a friction stress set by the DAPB energy, and through an effective stacking-fault energy, the stacking-fault energy minus half the DAPB energy. The strength of any SRO state is then that of the random alloy at the effective stacking-fault energy plus the friction, as the simulations confirm. If the effective stacking-fault energy is negative, the partials separate and the trailing one alone sets the strength. Because a higher effective stacking-fault energy weakens pinning, the first dislocation on a plane gains only 81--99\% of the friction. The DAPB created by the second dislocation has a much lower energy, so the plane softens once it has been sheared. For dislocations unloaded from their depinning threshold, changes in the stacking-fault energy inferred from the partial spacing track changes in the effective stacking-fault energy. Absolute values, however, are biased by pinning and depend strongly on how the dislocation came to rest. Within the present strengthening model, SRO states with the energetics considered here and with the measured strength increase of aged CrCoNi raise the spacing-derived stacking-fault energy by at most about 4~\mJ{}, well below the reported 15~\mJ{}.
\end{abstract}

\maketitle

\section{Introduction}

Chemical short-range order (SRO) in concentrated face-centered-cubic (fcc) solid solutions has been proposed as a way to tune strength and the deformation mechanism. The best studied case is CrCoNi. First-principles calculations predict that SRO raises its stacking-fault energy (SFE) by tens of \mJ{}~\cite{ding2018}. Zhang \textit{et al.}~\cite{zhang2020} reported that aging raises both the yield strength and the SFE obtained from the spacing of partial dislocations in transmission electron microscopy (TEM), the latter by about 15~\mJ{}. Whether SRO of the required degree forms in CrCoNi, and how it should be detected, is still debated~\cite{walsh2021,han2024}. The theory of SRO strengthening goes back to Fisher~\cite{fisher1954}, who pointed out that the first dislocation to glide on an ordered plane destroys order and must supply the energy this costs. Nag and Curtin~\cite{nag2024} built this idea into solute-strengthening theory. In their treatment the destroyed order gives an athermal stress $\tau_A=\gamma_{\rm SRO}/b$ on a rigid dissociated core, where $\gamma_{\rm SRO}$ is the energy per unit area of the destroyed order and $b$ is the length of the Burgers vector. SRO also changes the misfit contribution to strength.

A dissociated dislocation is not rigid, however, and SRO does not act on it as a whole. The stacking fault between the two partials, which we call the ribbon, costs the SFE per unit area. This pulls the leading partial back and the trailing partial forward. The diffuse antiphase-boundary (DAPB) energy, the energy of a plane sheared by a full Burgers vector relative to the ordered state~\cite{zhang2020}, appears only behind the trailing partial and holds it back. Both energies fluctuate in space, as the SFE of a random alloy does~\cite{zhao2019,shih2021}, and such fluctuations strengthen alloys in their own right~\cite{zeng2019,pei2023,lee2026}. The partials are also pinned by random misfit stresses, which differ between the two partials~\cite{geslin2021a,geslin2021b,rida2022}. Their spacing therefore fluctuates and is not fixed by the SFE alone~\cite{vaid2022,pei2021,shih2021}. From atomistic simulations, Shih \textit{et al.}~\cite{shih2021} concluded that solute pinning makes SFEs obtained from partial spacings unreliable in concentrated alloys.

In our previous paper~\cite{alava2026internal} we introduced a depinning model of a dissociated dislocation in random-alloy disorder and computed its athermal threshold with free and with frozen partial spacing. Here we add the stacking-fault and DAPB energies of an alloy with SRO, resolved by partial and by the number of dislocations that have already crossed the plane. We ask three questions. How does SRO strengthen a dissociated dislocation, compared with a rigid one? How does the second dislocation on a plane differ from the first? And what does the partial spacing of a dislocation at rest measure, and can SRO account for the TEM observations?

Answering these questions means passing information from the lattice to the scale of a dislocation line. At the atomic scale, first-principles calculations~\cite{ding2018,zhang2020} and our Monte Carlo simulations with published pair interactions~\cite{woodgate2023} give the energies of the glide plane in ordered CrCoNi. These are the rise of the SFE, the energy of the DAPB created by each successive dislocation, and the strength of their spatial fluctuations. At the mesoscale, these energies enter the depinning model of two interacting partials with nonlocal elasticity and random misfit stresses. The model returns the quantities that experiments measure: the critical resolved shear stress (CRSS), its change for the second dislocation on a plane, and the partial spacing from which an SFE is inferred. In between, we show that within the model the mean SRO energies enter only as a friction stress and as an effective SFE. The strength of any SRO state then follows from that of the random alloy at a shifted SFE, which the simulations compute.
There is a companion study~\cite{wu2026companion} that takes an atomistic route throughout, with molecular dynamics of Cr–Co–Ni and a machine-learned potential, and observes both branches that we derive in this paper.

\section{Model}
\label{sec:model}

\subsection{Partials in misfit disorder}

\begin{figure}[!htbp]
\includegraphics[width=0.82\linewidth]{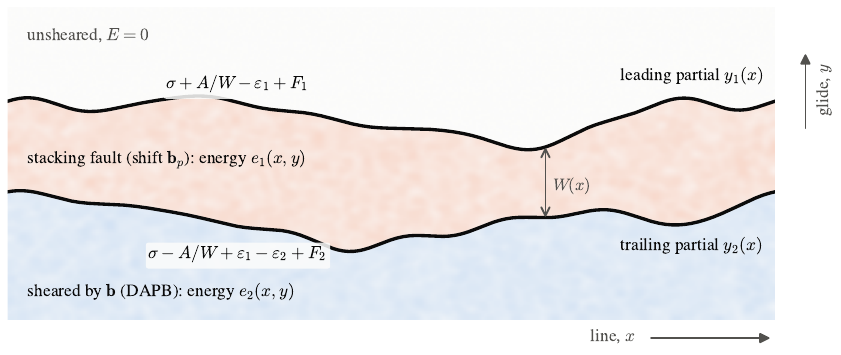}
\caption{The model. Two partials glide in a plane whose energy per area is $e_1$ inside the stacking fault and $e_2$ behind the trailing partial. Both energies fluctuate in space (illustrated by the shading). Labels give the stresses on each partial, Eqs.~\eqref{eq:y1}--\eqref{eq:y2}, without the elastic self-interaction. Averaging the fault energies maps the pair onto a random alloy with the effective SFE given by Eq.~\eqref{eq:map} under a friction stress, so that the CRSS is given by Eq.~\eqref{eq:taumap}.}
\label{fig:model}
\end{figure}

We use the model of Ref.~\cite{alava2026internal} and summarize it here. The numerical details are collected in Appendix~\ref{app:numerics}. An edge dislocation in an fcc crystal with lattice parameter $a_{\rm lat}$ splits into two Shockley partial dislocations. Their Burgers vectors have length $b_p=a_{\rm lat}/\sqrt6$ and are inclined by $\pm30^\circ$ to the full Burgers vector $\bm b$, with $b=a_{\rm lat}/\sqrt2$. The ribbon lies between the two partials. Each partial is a line in the glide plane. We use $x$ for the coordinate along the dislocation and $y$ for the coordinate in the glide direction. The leading partial sits at $y_1(x,t)$ and the trailing one at $y_2(x,t)$, and $W(x,t)=y_1-y_2$ is the local width of the ribbon (Fig.~\ref{fig:model}).

The partials move in overdamped motion, with a velocity proportional to the force on them. We divide every force per unit length by $b_p$, so that each term has the dimension of a stress. A shear stress $\tau$ applied along $\bm b$ then acts on each partial as $\sigma=\tau\cos30^\circ$. The CRSS is quoted as a value of $\tau$. Three further kinds of force act on the partials.

\paragraph*{Elasticity.} A curved partial is pulled straight by its own elastic field. For a displacement with wave number $q$ along the line, this restoring stress is $-K_s(q)$ times the amplitude, with
\begin{equation}
K_s(q)=\frac{2C_s}{a_c}\left[\frac1{a_c}-|q|K_1(|q|a_c)\right].
\label{eq:Ks}
\end{equation}
Here $K_1$ is a modified Bessel function, $a_c$ a core cutoff, and $C_s=\mu b_pK_{ii}/4\pi$ is set by the shear modulus $\mu$ and the energy factor $K_{ii}$ of a single partial~\cite{hirth1982}. At long wavelengths, $|q|a_c\ll1$, the kernel reduces to $C_sq^2\ln(2/|q|a_c)$, the line tension of a dislocation with its logarithmic dependence on wavelength~\cite{alava2026internal}. We write $\mathcal J[y]$ for this self-interaction in real space, and Appendix~\ref{app:numerics} gives its explicit form. The two partials also repel each other. For straight partials the repulsion is $A/W$, with $A=\mu b_pK_{12}/2\pi$ and $K_{12}$ the interaction energy factor of the pair. For edge partials and Poisson ratio $\nu=0.33$, isotropic elasticity gives $A=1.27\,C_s$. Ref.~\cite{alava2026internal} also derives a correction to the repulsion for curved partials. This correction is nonlocal along the line, and we evaluate it at the equilibrium width $W_0$ defined below.

\paragraph*{Stacking-fault energy.} In a random alloy the SFE is $\gamma_0$. The ribbon therefore pulls the leading partial back and the trailing partial forward with the stress $\gamma_0/b_p$. Balancing it against the repulsion gives the equilibrium width $W_0=b_pA/\gamma_0$.

\paragraph*{Misfit disorder.} Atoms of different sizes create random internal stresses. Following Refs.~\cite{geslin2021a,geslin2021b,rida2022}, we take them from the microelasticity model of a random alloy with size misfit, which gives the variance and the anisotropic spatial correlations of the shear stress. The stresses $F_1(x,y)$ and $F_2(x,y)$ on the two partials are the projections of this one stress field onto their Burgers vectors. Each has variance $\Delta_0$, which we call the misfit strength. Because the two Burgers vectors are $60^\circ$ apart, $F_1$ and $F_2$ at the same point are correlated with coefficient $\cos60^\circ=1/2$.

\paragraph*{Units.} The microelasticity model smooths the misfit stresses over a width $a\simeq0.23\,a_{\rm lat}$~\cite{geslin2021a}, and we measure lengths in units of $a$. For CrCoNi, with $a_{\rm lat}=3.57$~\AA, this gives $a=0.82$~\AA. Stresses are measured in units of $C_s/a$, which is 16.8~GPa for CrCoNi with $\mu=87$~GPa~\cite{laplanche2018}, and $\Delta_0$ in units of $(C_s/a)^2$. The core cutoff is $a_c=1.5a$.

\subsection{Stacking-fault and DAPB energies}

With SRO, the energy needed to shear the glide plane varies from place to place, and it depends on how far the plane has already been sheared. We keep the chemistry frozen while the dislocation moves and write the energy of the sheared glide plane as
\begin{equation}
E_{\rm f}=\int dx\left[\int_{y_2}^{y_1}e_1(x,y)\,dy+\int_{y_0}^{y_2}e_2(x,y)\,dy\right].
\label{eq:Ef}
\end{equation}
Here $e_1(x,y)$ is the energy per unit area of the plane sheared by $\bm b_p$, that is, of the ribbon. The energy $e_2(x,y)$ is that of the plane sheared by the full $\bm b$, behind the trailing partial. Both are measured from the unsheared plane, and $y_0$ is where the dislocation started. The forces on the partials are the derivatives of $E_{\rm f}$ with respect to their positions. Writing $\varepsilon_i=e_i/b_p$, the equations of motion are
\begin{align}
\partial_ty_1&=\mathcal J[y_1]+\sigma+\frac{A}{W}-\varepsilon_1(x,y_1)+F_1(x,y_1), \: \mathrm{and} \label{eq:y1}\\
\partial_ty_2&=\mathcal J[y_2]+\sigma-\frac{A}{W}+\varepsilon_1(x,y_2)-\varepsilon_2(x,y_2)+F_2(x,y_2),\label{eq:y2}
\end{align}
plus the nonlocal correction to the repulsion. The ribbon energy pulls the leading partial back and the trailing one forward. The DAPB energy acts on the trailing partial alone. In the random alloy $e_1=\gamma_0$ and $e_2=0$ on average, and Eqs.~\eqref{eq:y1}--\eqref{eq:y2} reduce to those of Ref.~\cite{alava2026internal}.

Successive dislocations on the same plane find it already sheared. Let $E[\bm t]$ be the energy per area of the plane sheared by $\bm t$, relative to the unsheared ordered state. The $n$-th dislocation shears a plane that has slipped by $(n-1)\bm b$, so the DAPB energy it leaves behind is $e_2^{(n)}=E[n\bm b]-E[(n-1)\bm b]$, and its ribbon energy is
\begin{equation}
e_1^{(n)}=E[(n-1)\bm b+\bm b_p]-E[(n-1)\bm b].
\label{eq:passage}
\end{equation}
Overbars denote averages over the plane. With SRO we write $\Delta\gamma=\bar e_1^{(1)}-\gamma_0$ for the rise of the SFE and $\gD^{(n)}=\bar e_2^{(n)}$ for the energy of the DAPB created by the $n$-th dislocation. Both fields are split into a mean and a fluctuation, $\varepsilon_i=\bar e_i/b_p+\eta_i(x,y)$. Here $\eta_1$ and $\eta_2$ are independent Gaussian fields with correlation $\Delta_i\exp(-d^2/2\xi^2)$ between points a distance $d$ apart. Their strengths $\Delta_1$ and $\Delta_2$ are estimated from atomistic data in Sec.~\ref{sec:fluct}. The ribbon fluctuations push the two partials in opposite directions: the leading partial feels $-\eta_1$ and the trailing one $+\eta_1-\eta_2$. They therefore act on the width with a correlation $-\Delta_1\exp(-W^2/2\xi^2)$ between the partials, opposite in sign to the misfit correlation. For a pair whose width is frozen at $W_0$, they reduce to a random-bond term $\eta_1(y_2)-\eta_1(y_1)$.

Each fault term depends only on the position of the partial it acts on. Adding these terms therefore does not change how the partials and the sites along the line are coupled, and the numerical method of Ref.~\cite{alava2026internal} applies unchanged. The no-passing property on which this method relies is discussed in Appendix~\ref{app:numerics}.

\section{Mapping onto the random alloy}
\label{sec:exact}

\subsection{Friction and effective stacking-fault energy}

With the mean and fluctuating parts separated, the mean fault terms in Eqs.~\eqref{eq:y1}--\eqref{eq:y2} are $-\bar e_1/b_p$ on the leading partial and $(\bar e_1-\bar e_2)/b_p$ on the trailing one. We take half of the DAPB term from each partial and absorb it into a shifted applied stress $\sigma'=\sigma-\bar e_2/2b_p$. The equations of motion then become those of the random alloy driven by $\sigma'$, with the fault fluctuations $\eta_1$, $\eta_2$ and with $\gamma_0$ replaced by the effective SFE
\begin{equation}
\Geff=\bar e_1-\frac{\bar e_2}{2}.
\label{eq:map}
\end{equation}
Two consequences follow. The first is that the CRSS of an SRO state is that of the random alloy with SFE $\Geff$ and the same fluctuations, plus a Fisher friction~\cite{fisher1954},
\begin{equation}
\tau_c=\tau_c^{\rm RA}(\Geff)+\frac{\gD}{b}.
\label{eq:taumap}
\end{equation}
If the width is frozen, $W\equiv W_0$, the mean internal force cancels and $\tau_c^{\rm frozen}=\tau_c^{\rm RA,frozen}+\gD/b$. For the first dislocation, the friction $\gD/b$ is then the term $\tau_A$ of Nag and Curtin~\cite{nag2024}, with $\gamma_{\rm SRO}=\gD^{(1)}$. The second consequence concerns a dislocation at rest. Zero applied stress corresponds to $\sigma'=-\bar e_2/2b_p$, so an unloaded SRO state is a random alloy at SFE $\Geff$ under a backward stress $\gD/b$.

It helps to separate what this mapping establishes from what it does not. Equations~\eqref{eq:map} and \eqref{eq:taumap} are an identity of the model equations, with one approximation: the nonlocal correction to the repulsion is evaluated at $W_0$ rather than at the shifted width $b_pA/\Geff$. The identity compares an SRO state with a random alloy that has the same misfit stresses and the same fault-energy fluctuations. In a real alloy, SRO may also change the misfit stresses~\cite{nag2024,rodney2025} and the fluctuations, and it correlates the disorder seen by successive dislocations. These effects are outside the model. The mapping therefore does not show that SRO acts on a real alloy only through $\gD$ and $\Geff$. Nor does it give the function $\tau_c^{\rm RA}(\gamma)$, the strength of the random alloy at an arbitrary SFE. That function depends on how free partials are pinned, and the simulations must supply it. They must also test the approximation for the nonlocal repulsion and describe dislocations at rest, where the backward stress acts and the outcome depends on history.

\subsection{Mean-field relations}

For straight partials without disorder, the sum and the difference of Eqs.~\eqref{eq:y1}--\eqref{eq:y2} give three simple relations. The sum shows that the pair glides only for $2\sigma b_p>\bar e_2$, that is, for $\tau>\gD/b$, since $b=2b_p\cos30^\circ$. The difference shows that the spacing satisfies $b_pA/W=\Geff$, both during glide and when the pair is arrested at threshold. We call $\GT\equiv b_pA/W$ the spacing-derived SFE. Without disorder it equals $\Geff$, not the rigid-shift SFE $\bar e_1$. With pinning the absolute value differs from $\Geff$. The simulations of dislocations at rest in Sec.~\ref{sec:spacing} show that changes of $\GT$ still track changes of $\Geff$. We characterize an SRO state by the ratio $r=\Delta\gamma/\gD^{(1)}$ of the rise of the ribbon energy to the DAPB energy of the first dislocation. Relative to the random alloy, the effective SFE of the first dislocation then shifts by
\begin{equation}
\Delta\Geff^{(1)}=\Delta\gamma-\tfrac12\gD^{(1)}=\bigl(r-\tfrac12\bigr)\gD^{(1)}.
\label{eq:shift}
\end{equation}

The third relation concerns an unloaded dislocation. Let $\sigma_1$ be the threshold of a single partial in the misfit disorder, the largest net stress that a partial can resist. At zero applied stress both partials then stay pinned as long as
\begin{equation}
\GT\in\bigl[\bar e_1-b_p\sigma_1,\;\bar e_1-\bar e_2+b_p\sigma_1\bigr].
\label{eq:window}
\end{equation}
This window has the width $2b_p\sigma_1-\bar e_2$. It closes when $\gD>2b_p\sigma_1$, that is, when the friction $\gD/b$ exceeds the single-partial pinning stress $\tau_1=\sigma_1/\cos30^\circ$. Beyond that point an unloaded dislocation cannot stay pinned and glides back.

Nothing in the mapping requires $\Geff$ to be positive. For $\Geff<0$ the relation $b_pA/W=\Geff$ has no solution. Under load the leading partial runs off, the ribbon grows without bound, and the dislocation glides only when the trailing partial does. Once the partials are far apart, the trailing partial feels neither the repulsion nor its nonlocal correction. For $\gamma<0$ the strength of the random alloy is therefore
\begin{equation}
\tau_c^{\rm RA}(\gamma)=\tau_{\rm trail}+\frac{2|\gamma|}{b},
\label{eq:decoupled}
\end{equation}
where $\tau_{\rm trail}$ is the threshold of the trailing partial on its own. The second term is the backward pull $|\gamma|/b_p$ of the ribbon on the trailing partial, converted to applied stress with $\sigma=\tau\cos30^\circ$ and $b=2b_p\cos30^\circ$. It involves no pinning. With $b=2.52$~\AA{} for CrCoNi, the strength therefore rises by 7.9~MPa for every \mJ{} by which $\gamma$ falls below zero, at any disorder strength. With Eq.~\eqref{eq:taumap}, an SRO state on this decoupled branch has $\tau_c=2(\bar e_2-\bar e_1)/b+\tau_{\rm trail}$. States with $\Geff>0$, whose partials keep a finite spacing, form the coupled branch.
The same criterion and the same decoupled threshold follow from the force balance of the two partials in the companion molecular dynamics study~\cite{wu2026companion}, derived there independently. Its simulations realize both branches: equiatomic CrCoNi with SRO glides decoupled, and Ni-rich alloys with SRO glide coupled, shifted by the Fisher friction and with the wider gliding spacing that $\gamma_{\rm eff}$ predicts.

\section{SRO inputs for CrCoNi}
\label{sec:inputs}

\subsection{Mean energies}

\begin{figure}[!htbp]
\includegraphics[width=\linewidth]{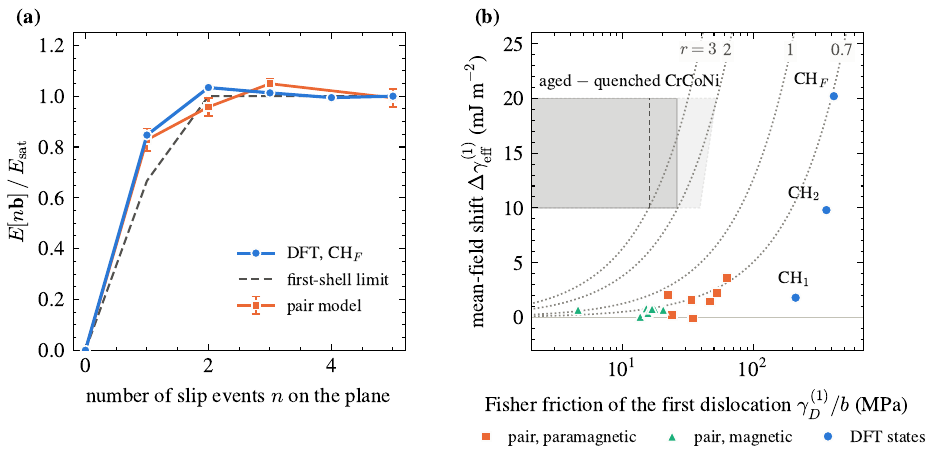}
\caption{SRO inputs. 
\textbf{(a)}~Cumulative DAPB energy after $n$ slip events on a plane, normalized by its saturated value: first-principles values for the most ordered CrCoNi state~\cite{zhang2020}, bond counting with the pair interactions of Ref.~\cite{woodgate2023} on Monte Carlo configurations at 500--1000~K (mean and standard error over temperatures), and the first-shell pair limit. 
\textbf{(b)}~Mean-field shift of the effective SFE of the first dislocation, Eq.~\eqref{eq:shift}, against its Fisher friction, for the states of Table~\ref{tab:states} and all pair-model temperatures. Dotted: $r=3$, 2, 1 and 0.7. Dark box: aged minus quenched CrCoNi~\cite{zhang2020}, a TEM SFE increase of $15\pm5$~\mJ{} at a friction no larger than the CRSS increase of about 16~MPa (dashed), or 26~MPa when the SRO-induced loss of misfit strengthening of Ref.~\cite{nag2024} is allowed for. Light extension: the friction allowed when the softening of Eq.~\eqref{eq:taumap} is included, at the largest softening slope found in the simulations (Sec.~\ref{sec:crconi}).}
\label{fig:inputs}
\end{figure}

\paragraph*{First principles.} Ding \textit{et al.}~\cite{ding2018} computed the SFE of CrCoNi in states of increasing SRO, generated by Monte Carlo with density-functional theory (DFT) energies. Zhang \textit{et al.}~\cite{zhang2020} tabulated the SFE and the saturated DAPB energy of four of these states, the random state (CH$_0$ in the notation of Ref.~\cite{ding2018}) and the ordered states CH$_1$, CH$_2$ and CH$_F$. From the random state to CH$_F$, the SFE rises from $-42.4$ to $30.0$~\mJ{} and the DAPB energy from $-1.0$ to $123.4$~\mJ{}. For the most ordered state they also give the DAPB energy after each of the first five slip events on a plane. The first dislocation accounts for 85\% of the saturated DAPB energy and the second for 19\% [Fig.~\ref{fig:inputs}(a)]. We assume the same split for CH$_1$ and CH$_2$. The ribbon energy of the second dislocation, $\bar e_1^{(2)}$, is not available. We take $\bar e_1^{(2)}-\gamma_0=0.7\,\Delta\gamma$, the mean ratio found in the pair model below. To test how much the results depend on this choice, we also run CH$_F$ with the factor 0.3 and with 1.2 in place of 0.7. Table~\ref{tab:states} lists the resulting inputs.

\paragraph*{Pair model.} We ran swap Monte Carlo for equiatomic CrCoNi with the four-shell pair interactions of Woodgate \textit{et al.}~\cite{woodgate2023}, using both their paramagnetic and their magnetically ordered sets, at $T_{\rm MC}=500$--$1500$~K in (111)-oriented cells of 6480 atoms. We computed $E[\bm t]$ by bond counting over all four shells, for three configurations and three planes per temperature, with a standard error of about 1~\mJ{}. Pairs at distances that occur only in the hexagonal close-packed stacking of the $\bm b_p$ shift were ignored, so these ribbon energies are the pair-chemical part only. The model reproduces the first-principles shape of $E[n\bm b]$: the first slip accounts for $0.83\pm0.04$ of the saturated energy, against 0.85 from first principles [Fig.~\ref{fig:inputs}(a)]. Both exceed the value 2/3 of a model with first-shell interactions only. The reason is geometric. A shift $\bm b$ creates new nearest-neighbour pairs across the plane from atoms that were first, second and third neighbours before, so one in three of the new pairs was a nearest-neighbour pair already. After a shift $2\bm b$ they were third, fifth and seventh neighbours, and the energy has saturated.

\paragraph*{Transfer to the model.} From both sources we take only the changes caused by SRO and add them to the random alloy of the simulations. The ribbon energy of an SRO state is $\gamma_0+\Delta\gamma$, with $\gamma_0=31$ or 78~\mJ{} for the two equilibrium widths used in the simulations of Sec.~\ref{sec:methods}, and with $\Delta\gamma$ taken relative to the random state of the same calculation. The DAPB energies are used as they are, since they vanish in the random state ($-1.0$~\mJ{} in DFT). The absolute DFT SFEs are not used. That of the random state, $-42.4$~\mJ{}, is negative, while TEM gives about 22~\mJ{} for CrCoNi~\cite{laplanche2017}. The transfer assumes that the SRO-induced changes do not depend on this baseline. The comparison with experiment in Sec.~\ref{sec:crconi} also uses only changes, between aged and quenched material. The baseline also decides on which side of $\Geff=0$ a state lies. With increments on a positive baseline, every state has $\Geff=\gamma_0+\Delta\Geff^{(1)}$ with $\Delta\Geff^{(1)}\ge-0.15$~\mJ{} (Table~\ref{tab:states}), well above zero. With the absolute DFT energies, $\Geff$ would lie between $-42$ and $-22$~\mJ{} for all four states, and every state would be on the decoupled branch of Eq.~\eqref{eq:decoupled}. Our simulations are on the coupled branch, which is consistent with the finite partial spacings measured in quenched CrCoNi~\cite{laplanche2017}.
The companion molecular dynamics study~\cite{wu2026companion} takes the other reading. Its potential places random CrCoNi within the range of first-principles SFEs, SRO raises the SFE into the measured range~\cite{wu2026machine}, and every equiatomic SRO state lies on the decoupled branch. Which reading applies depends on whether SRO accounts for the gap between computed and measured SFEs. We return to this in the discussion of aged CrCoNi.

\begin{table}[!htbp]
\caption{SRO states for CrCoNi (\mJ{} unless stated). DFT: SFE rise and DAPB energies from Ref.~\cite{zhang2020} (states of Ref.~\cite{ding2018}), with the 85/19\% split of CH$_F$ assumed for CH$_1$ and CH$_2$. Pair model: bond counting with the interactions of Ref.~\cite{woodgate2023} on Monte Carlo configurations at the stated temperature, paramagnetic set except for the last row, standard error about 1. $\alpha^{(1)}_{\rm CrCr}$ is the first-shell Warren--Cowley parameter of the pair-model configurations, and $r$ and $\Delta\Geff^{(1)}$ are those of Eq.~\eqref{eq:shift}.}
\label{tab:states}
\begin{ruledtabular}
\begin{tabular}{llcccccccc}
source & state & $\alpha^{(1)}_{\rm CrCr}$ & $\Delta\gamma$ & $\gD^{(1)}$ & $\gD^{(2)}$ & $\bar e_1^{(2)}-\gamma_0$ & $r$ & $\Delta\Geff^{(1)}$ & $\gD^{(1)}/b$ (MPa)\\
\colrule
DFT & CH$_1$ & & 28.5 & 53 & 12 & ($0.7\Delta\gamma$) & 0.54 & 2.0 & 210\\
DFT & CH$_2$ & & 55.7 & 92 & 21 & ($0.7\Delta\gamma$) & 0.61 & 9.7 & 365\\
DFT & CH$_F$ & & 72.4 & 104.5 & 23.1 & ($0.7\Delta\gamma$) & 0.69 & 20.2 & 414\\
pair & 1500\,K & 0.12 & 4.9 & 5.6 & 0.7 & 2.5 & 0.88 & 2.1 & 22\\
pair & 1000\,K & 0.17 & 4.2 & 8.7 & 2.8 & 3.8 & 0.48 & $-0.15$ & 34\\
pair & 700\,K & 0.20 & 7.3 & 11.8 & 2.6 & 4.0 & 0.62 & 1.4 & 47\\
pair (mag.) & 1000\,K & 0.11 & 1.8 & 3.4 & 1.6 & 1.0 & 0.53 & 0.1 & 13\\
\end{tabular}
\end{ruledtabular}
\end{table}

\paragraph*{What the inputs say.} For the states of Table~\ref{tab:states}, the two sources differ by about a factor of ten in DAPB energy, but they agree on $r$, which lies between 0.5 and 0.9 for all of them. By Eq.~\eqref{eq:shift}, the effective SFE of the first dislocation then shifts by at most $0.4\,\gD^{(1)}$, while its friction is $\gD^{(1)}/b$ [Fig.~\ref{fig:inputs}(b)]. In the pair model, the friction stays below 63~MPa and the shift below 4~\mJ{} for all Monte Carlo temperatures down to 500~K. The DFT states shift by up to 20~\mJ{}, at frictions of 210--415~MPa.

\subsection{Fluctuations}
\label{sec:fluct}

Let $e_S$ be a fault energy averaged over a patch of area $S$. For patches larger than the correlation area, its variance falls as $1/S$, so that $\mathcal R=S\,{\rm Var}[e_S]$ does not depend on $S$. We use $\mathcal R$ to characterize the strength of the fluctuations. In the embedded-atom-method (EAM) data of Zhao \textit{et al.}~\cite{zhao2019} for NiFe, $\mathcal R$ stays at $1.0$--$1.3\times10^5$~(\mJ{})$^2$\,\AA$^2$ over a 350-fold range of fault area. For a Gaussian field with correlation $\Delta\exp(-d^2/2\xi^2)$ in stress units, $\Delta=\mathcal R/(2\pi\xi^2b_p^2)$. We use $\xi=3a$, about one nearest-neighbour distance. Table~\ref{tab:fluct} collects the available values. The isotropic and everywhere positive Gaussian correlation is a simplification. In Al--Mg, Lee \textit{et al.}~\cite{lee2026} find SFE fluctuations that are correlated over 10--15~\AA{}, anisotropic and negatively correlated along the slip direction, and this negative correlation lowers the CRSS compared with uncorrelated fluctuations. The strengthening by fault fluctuations that we find in the simulations (Sec.~\ref{sec:strength}) might therefore depend on the form of the correlation, not only on $\mathcal R$.

For the ribbon we take the CrCoNi value of Ding \textit{et al.}~\cite{ding2018}, $\mathcal R_1\approx1.6\times10^5$~(\mJ{})$^2$\,\AA$^2$, which gives $\Delta_1=7.0\times10^{-4}(C_s/a)^2$. Its spread hardly changes with SRO~\cite{ding2018}, and we use the same $\Delta_1$ for all SRO states. 
The pair-chemical part alone is about ten times smaller. For the DAPB only the chemical part exists. Bond counting agrees with the analytic random-alloy result of Nag and Curtin~\cite{nag2020,nag2021corr}, their Eq.~(23), evaluated with the same interactions. We use $\mathcal R_2\approx3\times10^4$~(\mJ{})$^2$\,\AA$^2$, which gives $\Delta_2=1.3\times10^{-4}(C_s/a)^2$. This value is for the paramagnetic interactions, and the magnetic set gives about a third of it. As for the ribbon, we use the same $\Delta_2$ for all SRO states.
Atomistic maps of the glide plane in the companion study~\cite{wu2026companion} show that the segment-averaged strength of the fluctuations does change with SRO. In equiatomic CrCoNi, the fault-energy channel is 2.3--3.4 times stronger than the misfit-stress channel, and both grow 2--3-fold from weak to strong order. In Ni-rich alloys, SRO raises the stress channel by an order of magnitude while the fault channel stays the same or weakens. Here, by contrast, misfit is the larger source of pinning and all disorder strengths are held fixed across SRO states, a simplification whose effect a direct mapping of the measured fields onto the model would quantify.

For the second dislocation we redraw both fault fields independently and keep the misfit field. This is a simplification. In a real plane, the fault energies seen by the second dislocation are those of a plane that the first one has already sheared, and they are correlated with what the first dislocation saw. Our second-passage results therefore describe the effect of the changed mean energies, with fluctuations of the same strength but no memory of the first passage.

\begin{table}[!htbp]
\caption{Strength $\mathcal R$ of fault-energy fluctuations in random alloys, in $10^4$~(\mJ{})$^2$\,\AA$^2$. MEAM: modified EAM.}
\label{tab:fluct}
\begin{ruledtabular}
\begin{tabular}{llll}
quantity & system and method & $\mathcal R$ & source\\
\colrule
SFE (ribbon), total & CrCoNi, DFT, 162~\AA$^2$ cells & 16 & \cite{ding2018}\\
SFE (ribbon), total & NiFe, EAM, 97--34\,000~\AA$^2$ & 10--13 & \cite{zhao2019}\\
SFE (ribbon), total & NiCo, MEAM, 87~\AA$^2$ patches & 2.7--5.0 & \cite{shih2021}\\
ribbon, pair-chemical part & CrCoNi, pair model (para./mag.) & 1.7 / 0.6 & this work, \cite{woodgate2023}\\
DAPB (full slip), pair-chemical & CrCoNi, pair model (para./mag.) & 2.4--3.7 / 0.6--1.2 & this work, \cite{woodgate2023}\\
DAPB (full slip), analytic & same interactions, Eq.~(23) of Ref.~\cite{nag2020} & 3.2 / 1.1 & \cite{nag2020,nag2021corr}\\
\end{tabular}
\end{ruledtabular}
\end{table}

\section{Simulations}
\label{sec:methods}

\paragraph*{Thresholds.} For each disorder realization we compute the athermal CRSS twice. In the free pair, each partial follows its own equation of motion, so the width of the ribbon varies along the line and in time. In the frozen pair, the width is held at $W_0$ at every point, and the two partials bend and glide together as one line. At a fixed stress, the partials are relaxed until they either arrest or have advanced by more than the period of the disorder in the glide direction, after which they can never arrest. A binary search on the applied stress then locates the threshold to a relative accuracy of $10^{-3}$. Deciding the outcome of each trial in this way is rigorous when the dynamics obeys no-passing~\cite{middleton1992}. With the physical kernel, no-passing is not strictly guaranteed where the ribbon is wider than $W_0$. Appendix~\ref{app:numerics} discusses this and the evidence that it does not affect the thresholds. We obtain $\sigma_1$ from a reference run with the partials decoupled (no repulsion, no SFE and no mean ribbon force, fluctuations kept), as the stress at which both partials have depinned. Running the binary search for one partial at a time, and asking only whether that partial depins, gives $\tau_{\rm trail}$ of Eq.~\eqref{eq:decoupled} and the corresponding threshold of the leading partial. In the simulations the friction enters through the shifted stress $\sigma'$ of Sec.~\ref{sec:exact}, but all thresholds are reported as values of the applied stress~$\tau$.

\paragraph*{Dislocations at rest.} We bring dislocations to rest at zero applied stress in two ways. In protocol P1 (unloading), the pinned configuration just below the threshold is relaxed at zero applied stress. In protocol P2 (release), straight partials placed at a spacing $W_{\rm init}=0.5$, 1 or $2\,W_0$ are relaxed at zero applied stress. Zero applied stress means a negative $\sigma'$, so a relaxation can also end in back-glide, which we detect in the same way as depinning. From an arrested configuration we compute $\GT$ from the mean width $\langle W\rangle$ along the line, and a local $\GT(x)$ from $W(x)$ averaged over 1.5~nm, the resolution of weak-beam imaging.

\paragraph*{Parameters.} The line length is $L=2048a=168$~nm and the disorder period in the glide direction is $L_y=528a=43$~nm. We use $W_0=40a$ and $100a$, that is, $\gamma_0=78$ and 31~\mJ{}. The second value is close to the measured SFEs of CrCoNi and CrMnFeCoNi~\cite{laplanche2017}. The misfit strengths $\Delta_0=0.0025$ and $0.005\,(C_s/a)^2$ both lie within the range $(1$--$5)\times10^{-3}\,(C_s/a)^2$ that Ref.~\cite{alava2026internal} calibrated for alloys of the Cantor family. The SRO states are the random alloy, the pair model at 1500 and 700~K, and DFT CH$_1$ and CH$_F$, each for the first and the second dislocation and all with the fault fluctuations of Sec.~\ref{sec:fluct}. For the random alloy and the pair model at 1000~K, we also switch the fluctuations off and double them. Each point has 50 realizations. All points share the misfit realizations, and points with the same passage and fluctuation strength also share the fault fields. Differences between SRO states are therefore paired realization by realization. A size check at $L=4096a$ (20 realizations) changes $\tau_c$ by 0.25\% and leaves all paired differences unchanged within their errors. To follow the random alloy towards $\gamma=0$, we also run the free pair alone at $W_0=155a$ and $310a$ ($\gamma_0=20$ and 10~\mJ{}), with 50 realizations at both $\Delta_0$.

\paragraph*{Absolute strength.} The random alloy at $\Delta_0=0.0025$ with the CrCoNi fault fluctuations has a CRSS of 400--450~MPa. This is about twice the measured 0~K value of CrCoNi, 225~MPa~\cite{li2022}. The calibration of Ref.~\cite{alava2026internal} matched the frozen pair with misfit disorder alone. The free spacing and the fault fluctuations both add to this, by factors of 1.3--1.4 and 1.2, as the results for the random alloy in Sec.~\ref{sec:strength} show. Pairing realizations removes the statistical noise of the disorder from differences between SRO states, but it does not remove this calibration error, because how much a change of SFE softens the pinning depends on how strong the pinning is. We therefore distinguish two kinds of result. The decomposition into a friction and an effective SFE, Eq.~\eqref{eq:taumap}, follows from the structure of the equations and does not depend on the calibration. Quantities set by the pinning strength, such as the strengthening fractions, the window of Eq.~\eqref{eq:window} and back-glide, do. We report them at both $\Delta_0$, and in the discussion of rigid and dissociated cores (Sec.~\ref{sec:rigid}) we estimate the strengthening fractions at the strength of CrCoNi.

\section{Results}
\label{sec:results}

\subsection{Strength}
\label{sec:strength}

\paragraph*{Random alloy.} At $\Delta_0=0.0025$ the CRSS is 402~MPa for $W_0=40a$ and 450~MPa for $100a$, and at $\Delta_0=0.005$ it is 601 and 655~MPa. At both disorder strengths, freeing the spacing raises the CRSS over that of the frozen pair by a factor of 1.3 for $W_0=40a$ and 1.4 for $100a$. Without fault fluctuations these factors hardly change, and for $W_0=40a$ they agree with Ref.~\cite{alava2026internal}, which used the same kernel. Two independent partials have a threshold of 499~MPa at $\Delta_0=0.0025$ and 704~MPa at 0.005, whatever $W_0$. Of the two, the trailing partial is the stronger one by 10--20~MPa, because it feels both fault fluctuations. The ratio $b_p\sigma_1/\gamma_0$ is 0.81 for $W_0=40a$ and 2.0 for $100a$ at the weaker disorder.

\begin{figure}[!htbp]
\includegraphics[width=0.94\linewidth]{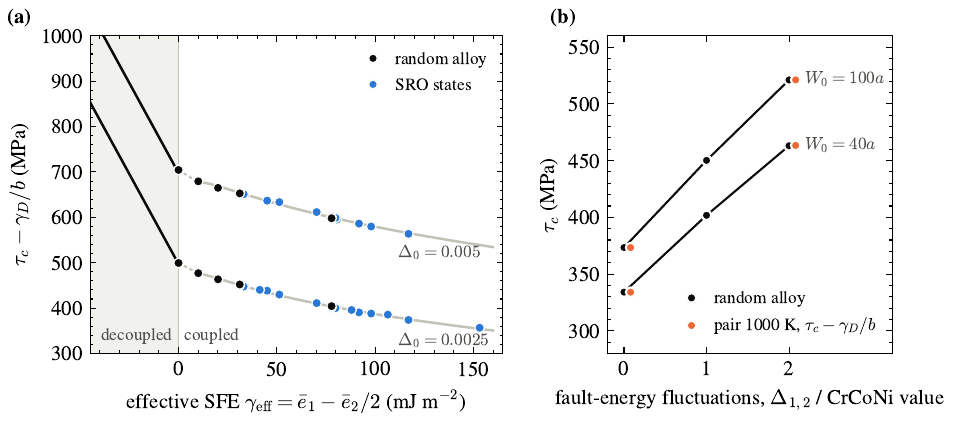}
\caption{Strength. 
\textbf{(a)}~CRSS minus the Fisher friction against the effective SFE $\Geff$. Blue: all SRO states (pair model and DFT, first and second dislocations, $W_0=40a$ and $100a$). Black: the random alloy at $W_0=40a$, $100a$, $155a$ and $310a$, and two independent partials at $\Geff=0$. The upper set is for $\Delta_0=0.005$, the lower one for 0.0025. Grey: fit quadratic in $\ln\Geff$ for $\Geff\ge10$~\mJ{}, dotted between 10 and 0. Black lines: the decoupled branch, Eq.~\eqref{eq:decoupled}, from the thresholds of the trailing partial on its own. Standard errors are smaller than the symbols. The collapse confirms Eq.~\eqref{eq:taumap}, and the curve is $\tau_c^{\rm RA}(\gamma)$. The frozen pair (not shown) gains exactly $\gD/b$. 
\textbf{(b)}~CRSS against the strength of the fault-energy fluctuations in units of the CrCoNi values ($\mathcal R_1=1.6\times10^5$, $\mathcal R_2=3\times10^4$~(\mJ{})$^2$\,\AA$^2$), $\Delta_0=0.0025$, for $W_0=40a$ and $100a$. Black: random alloy. Orange: pair model at 1000~K minus its friction, drawn slightly to the right so that both are visible. The two coincide. $L=2048a$, 50 realizations per point.}
\label{fig:strength}
\end{figure}

\paragraph*{Strength against the effective SFE.} Figure~\ref{fig:strength}(a) plots $\tau_c-\gD/b$ against $\Geff$ for all SRO states, first and second dislocations, both $W_0$ and both $\Delta_0$. At each $\Delta_0$ all points fall within about 4~MPa of one curve. By Eq.~\eqref{eq:taumap}, this curve is $\tau_c^{\rm RA}(\gamma)$, the strength of the random alloy as a function of its SFE, which the random-alloy points at four values of $W_0$ trace directly. The figure shows three things. First, it confirms Eq.~\eqref{eq:taumap} numerically. Second, the approximation for the nonlocal repulsion is harmless: points at $W_0=100a$ with $\Geff=106$~\mJ{}, whose mean spacing of $29a$ is far from $W_0$, lie on the curve traced by $W_0=40a$. Third, and not contained in the identity, the strength of the random alloy decreases as its SFE rises. Over the range of $\Geff$ covered by the SRO states, it falls by 0.6--1.3~MPa for every \mJ{}, and we call this rate the softening slope. A narrower pair is pinned less. This agrees with Ref.~\cite{alava2026internal}, where the gain from freeing the spacing increases with the equilibrium width.

\paragraph*{Through zero effective SFE.} As $\gamma$ falls below 31~\mJ{}, the strength keeps rising, and ever faster [Fig.~\ref{fig:strength}(a)]. Between 10~\mJ{} and zero it rises by 2.2--2.5~MPa for every \mJ{}, about twice the largest softening slope of the SRO states. At $\gamma=0$ the pair has become two independent partials, whose thresholds were given above. Below zero the curve follows Eq.~\eqref{eq:decoupled}, with the slope $-7.9$~MPa per \mJ{}. Equation~\eqref{eq:decoupled} assumes that the leading partial runs off before the trailing one depins. This holds in every realization for $|\gamma|\ge5$~\mJ{}, because the leading partial alone is either the weaker one or stronger by less than $4|\gamma|/b$. The strength of the random alloy is thus continuous and monotone through $\gamma=0$, with a kink there.

\paragraph*{Strengthening by SRO.} The CRSS increase of an SRO state over the random alloy is therefore the friction reduced by this softening. For the frozen pair it is exactly $\gD/b$. For the free pair and the first dislocation it is 81--99\% of the friction for all states, both $W_0$ and both $\Delta_0$. The fraction is lowest, 81--91\%, for the pair model at 1500~K (Table~\ref{tab:results}). This state has the largest $r$ and therefore, by Eq.~\eqref{eq:shift}, the largest shift of $\Geff$ relative to its friction. The pair model at 1000~K has $\Delta\Geff^{(1)}=-0.15$~\mJ{} and gains its full friction, $1.00\pm0.01$, also with the fault fluctuations switched off or doubled. The rigid-core term $\tau_A$ is thus an upper bound for the free pair whenever SRO raises $\Geff$.

\paragraph*{Fault-energy fluctuations.} At their CrCoNi strength, the fault fluctuations raise the CRSS of the random alloy by 68--77~MPa, about 20\%, and doubling them adds about as much again [Fig.~\ref{fig:strength}(b)]. The frozen pair gains about 50~MPa. These gains exceed the friction of any pair-model state. The pair model at 1000~K, minus its friction, coincides with the random alloy at every fluctuation strength, so the fluctuations and the SRO friction add.

\subsection{Partial spacing at rest}
\label{sec:spacing}

\begin{figure}[!htbp]
\includegraphics[width=0.8\linewidth]{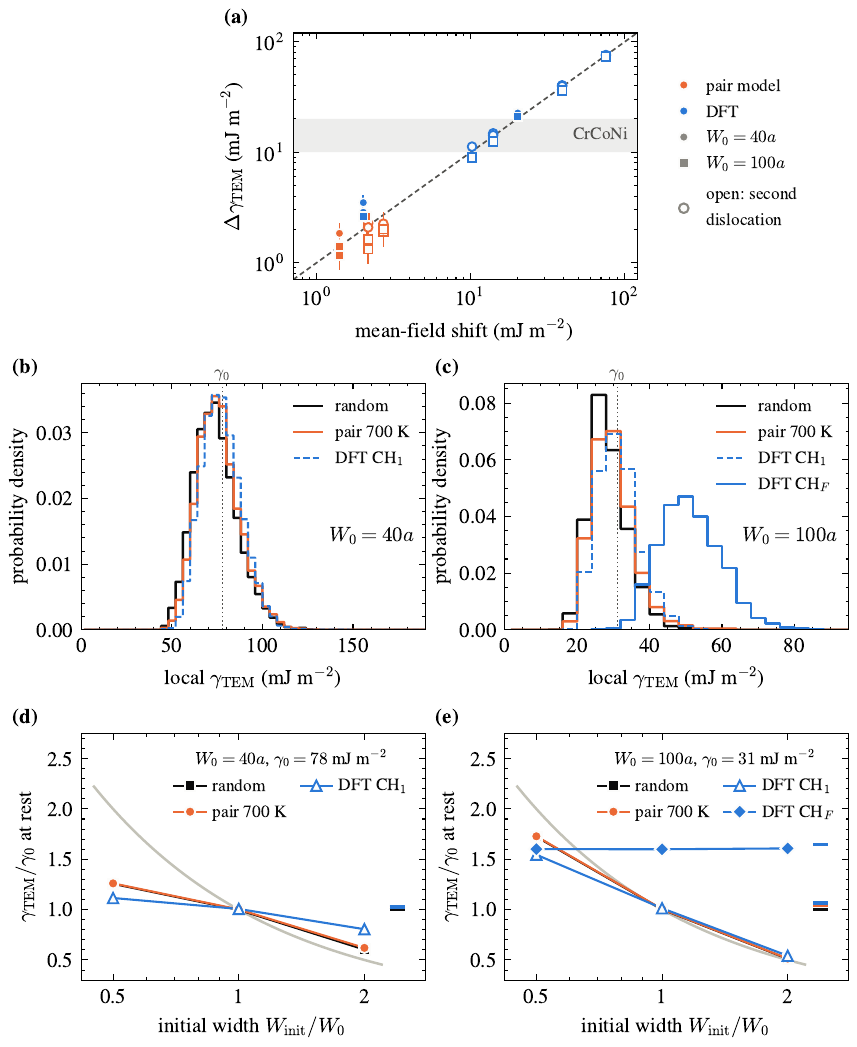}
\caption{Partial spacing at rest. Panel (a) shows changes between SRO states, panels (b--e) absolute values. 
\textbf{(a)}~Change of $\GT$ after unloading from the threshold (P1), relative to the random alloy on the same realizations, against the mean-field shift $\Delta\Geff$, at $\Delta_0=0.0025$ and 0.005. Dashed: equality. Band: aged minus quenched CrCoNi~\cite{zhang2020}, $15\pm5$~\mJ{}. 
\textbf{(b,~c)}~Distribution of the local $\GT(x)$, with $W(x)$ averaged over 1.5~nm, after unloading, first dislocation, $\Delta_0=0.0025$. Dotted: $\gamma_0$. 
\textbf{(d,~e)}~$\GT$ at rest after release at zero applied stress from straight partials at $W_{\rm init}$ (P2), first dislocation, $\Delta_0=0.0025$. Grey: spacing unchanged, $\gamma_0W_0/W_{\rm init}$. Bars at the right: $\Geff/\gamma_0$. DFT CH$_F$ at $W_0=40a$ is omitted (98\% back-glide).}
\label{fig:spacing}
\end{figure}

\paragraph*{Changes track the effective SFE.} After unloading from the threshold (P1), we compare $\GT$ of each SRO state with that of the random alloy on the same realizations. The change follows the mean-field shift $\Delta\Geff$ [Fig.~\ref{fig:spacing}(a)]. Over shifts from 1.2 to 76~\mJ{}, the two agree within 1.5~\mJ{} for 31 of the 35 points and within 3.1~\mJ{} for all of them. Table~\ref{tab:results} gives the shifts of the individual states. Changes of the spacing therefore measure changes of $\Geff$, not of the rigid-shift SFE $\bar e_1$, and the DAPB energy enters with weight $-1/2$. This holds for a controlled protocol and for averages over many realizations. Absolute values behave differently, as the next two paragraphs show.

\paragraph*{Absolute values: bias and scatter.} Pinning biases the absolute spacing. Unloaded random-alloy dislocations sit wider than $W_0$. At $\Delta_0=0.0025$, $\GT/\gamma_0$ is 0.93 for $W_0=40a$ and 0.90 for $100a$. Without fault fluctuations the ratios are 0.97 and 0.96, and with doubled fluctuations 0.91 and 0.85. The bias grows with the pinning strength, and at $\Delta_0=0.005$ the ratios are 0.91 and 0.87. It is larger for the wider ribbon, which has the larger $b_p\sigma_1/\gamma_0$. The bias is similar in all SRO states, which is why it cancels in the changes above. Locally, at 1.5~nm resolution, $\GT(x)$ scatters by 16--17\% of $\gamma_0$ at $\Delta_0=0.0025$ and by 18--21\% at 0.005 [Fig.~\ref{fig:spacing}(b,c)]. Averaged over the 168~nm of one line, the scatter falls to 2.4--4.9~\mJ{}. The distributions for the random alloy, the pair model and DFT CH$_1$ are nearly indistinguishable. The spacing decorrelates along the line over about $2W_0$, that is, over about 7~nm for $W_0=40a$ and 14--18~nm for $100a$. An image of a 100~nm segment therefore averages over only 3--7 independent stretches.

\paragraph*{Absolute values: history.} Straight partials released at zero stress (P2) stay close to where they start [Fig.~\ref{fig:spacing}(d,e)]. Consider the random alloy at $\Delta_0=0.0025$ and $W_0=100a$, where $\gamma_0=31$~\mJ{}. Partials started at half the equilibrium spacing come to rest at $\GT=54$~\mJ{}, and partials started at twice that spacing at 16~\mJ{}, the value at which they started. For $W_0=40a$ the spacing relaxes more, but it still ends well away from equilibrium. All values lie inside the window of Eq.~\eqref{eq:window}, which at this disorder strength is wider than $\gamma_0$ itself. The pair-model states behave in the same way. The DFT states with a large friction do not. For CH$_F$ at $W_0=100a$, all three starting spacings end at $\GT\approx50$~\mJ{}, close to $\Geff=51.3$~\mJ{}. The backward stress $\gD/b$ makes the pair retreat until it is caught in the same pinned configurations, and the memory of the starting spacing is lost. At $\Delta_0=0.005$, where pinning is stronger relative to the friction, the memory returns.

\paragraph*{Back-glide.} At zero stress, 49 of the 50 first dislocations of DFT CH$_F$ at $W_0=40a$ and $\Delta_0=0.0025$ glide back. At $W_0=100a$, 6\% do, and none of 20 at $L=4096a$. No other state glides back. What decides is the ratio of the friction to the pinning part of the threshold, $(\gD/b)/(\tau_c-\gD/b)$. It is slightly above 1 in the first case, slightly below 1 in the second, and at most 0.71 in all other states. Back-glide thus sets in at a ratio of 1, as the window of Eq.~\eqref{eq:window} predicts with the pinning stress of the pair in place of $\sigma_1$.

\subsection{First and second dislocation}
\label{sec:second}

\begin{figure}[!htbp]
\includegraphics[width=0.94\linewidth]{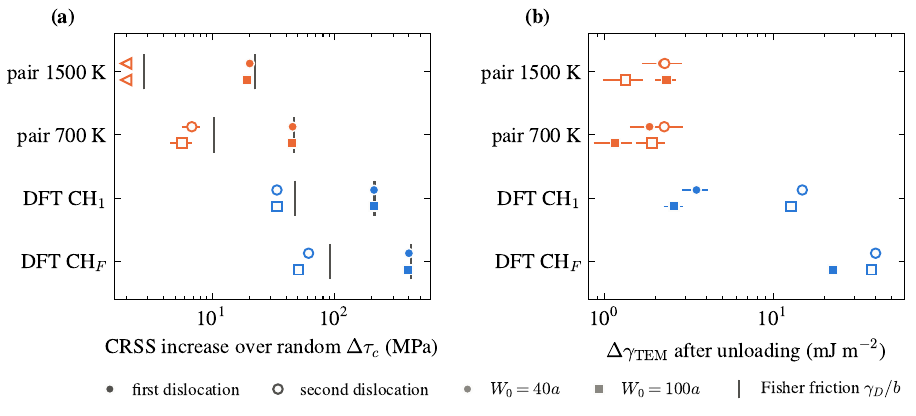}
\caption{First (filled) and second (open) dislocation on a plane, $\Delta_0=0.0025$, $W_0=40a$ (circles) and $100a$ (squares). 
\textbf{(a)}~CRSS increase over the random alloy on the same realizations. Ticks: Fisher friction $\gD/b$ of each. Arrows: below 2~MPa, consistent with zero. 
\textbf{(b)}~Change of the spacing-derived SFE after unloading. The first dislocation of DFT CH$_F$ at $W_0=40a$ is omitted (98\% back-glide).}
\label{fig:passages}
\end{figure}

The DAPB created by the second dislocation on a plane has about a fifth of the energy of that created by the first, while the ribbon energy stays raised. Its friction is therefore much smaller (Fig.~\ref{fig:passages}, Table~\ref{tab:results}). In the pair model at 1500~K this friction is only 2.8~MPa, and the CRSS of the second dislocation equals that of the random alloy within 1~MPa. In the other states, the second dislocation gains only 55--75\% of its friction, less than the first, because its $\Delta\Geff$ is larger relative to its friction. The passage of the first dislocation therefore softens the glide plane. At $\Delta_0=0.0025$, the second dislocation is weaker than the first by 20--40~MPa in the pair model and by 170--340~MPa for the DFT states.

The spacing of the second dislocation also follows $\Delta\Geff$ [Fig.~\ref{fig:passages}(b)]. In the pair model it shifts by about as much as that of the first. For the DFT states it shifts much more than for the first dislocation, by up to 40~\mJ{} for CH$_F$. The reason is that $\Geff$ keeps the raised ribbon energy while losing most of the DAPB term. This result depends on the assumed $\bar e_1^{(2)}$. For CH$_F$, the alternative factors 0.3 and 1.2 give shifts of 9--11 and 74--76~\mJ{}, again equal to $\Delta\Geff$ within 2~\mJ{}.

\begin{table}[!htbp]
\caption{Paired differences from the random alloy, $\Delta_0=0.0025$, $L=2048a$, 50 realizations, mean $\pm$ standard error. $n$: first or second dislocation. $\gD/b$: friction (MPa). $\Delta\Geff$: mean-field shift (\mJ{}). $\Delta\tau_c$: CRSS increase of the free pair (MPa). $\Delta\GT$: change of the spacing-derived SFE after unloading (\mJ{}). BG: percentage gliding back at zero stress. --: only one realization stays pinned.}
\label{tab:results}
\begin{ruledtabular}
\begin{tabular}{llcc|ccc|ccc}
 & & & & \multicolumn{3}{c|}{$W_0=40a$ ($\gamma_0=78$~\mJ{})} & \multicolumn{3}{c}{$W_0=100a$ ($\gamma_0=31$~\mJ{})}\\
state & $n$ & $\gD/b$ & $\Delta\Geff$ & $\Delta\tau_c$ & $\Delta\GT$ & BG & $\Delta\tau_c$ & $\Delta\GT$ & BG\\
\colrule
pair 1500\,K & 1 & 22.2 & 2.1 & 20.3$\pm$1.0 & 2.2$\pm$0.5 & 0 & 19.4$\pm$1.2 & 2.3$\pm$0.3 & 0\\
 & 2 & 2.8 & 2.1 & 0.0$\pm$1.0 & 2.3$\pm$0.6 & 0 & $-$0.8$\pm$1.0 & 1.3$\pm$0.4 & 0\\
pair 700\,K & 1 & 46.7 & 1.4 & 45.3$\pm$0.8 & 1.8$\pm$0.4 & 0 & 45.0$\pm$0.9 & 1.2$\pm$0.3 & 0\\
 & 2 & 10.3 & 2.7 & 6.8$\pm$1.2 & 2.2$\pm$0.6 & 0 & 5.7$\pm$1.2 & 1.9$\pm$0.4 & 0\\
DFT CH$_1$ & 1 & 210.0 & 2.0 & 208.1$\pm$1.0 & 3.5$\pm$0.6 & 0 & 207.2$\pm$1.2 & 2.6$\pm$0.3 & 0\\
 & 2 & 47.5 & 13.9 & 33.7$\pm$1.8 & 14.8$\pm$0.6 & 0 & 33.9$\pm$2.3 & 12.7$\pm$0.5 & 0\\
DFT CH$_F$ & 1 & 414.0 & 20.2 & 400.2$\pm$1.9 & -- & 98 & 393.6$\pm$2.1 & 22.4$\pm$0.6 & 6\\
 & 2 & 91.5 & 39.1 & 61.0$\pm$2.0 & 40.3$\pm$0.7 & 0 & 50.5$\pm$2.0 & 38.1$\pm$0.6 & 0\\

\end{tabular}
\end{ruledtabular}
\end{table}

\section{Discussion}
\label{sec:discussion}

\subsection{Rigid and dissociated cores}
\label{sec:rigid}

For the first dislocation, the free pair gains 81--99\% of the rigid-core term $\tau_A$ of Nag and Curtin~\cite{nag2024}. The difference comes from the effective SFE. SRO raises it, which makes the free pair narrower and less strongly pinned, by 0.6--1.3~MPa per \mJ{} in our model. The second dislocation, whose effective SFE rises more, gains 55--75\% of its friction. The decoupled branch gives the same picture. Relative to a random alloy on that branch, Eq.~\eqref{eq:decoupled} gives a gain of $2(1-r)\gD/b$, again below the rigid-core value for $r>\tfrac12$. The fault-energy fluctuations of the random alloy, which strength theories of SRO usually omit, add about 20\% to the CRSS at their first-principles strength for CrCoNi. Lee \textit{et al.}~\cite{lee2026} likewise find that SFE fluctuations raise the CRSS of Al--Mg, by less than the solute misfit does.

The strengthening fractions depend on the pinning strength, which our model overestimates by a factor of about two (Sec.~\ref{sec:methods}). The softening slope is 0.16--0.29\% of $\tau_c$ per \mJ{} at both disorder strengths, so for a CRSS of 225~MPa we expect 0.4--0.7~MPa per \mJ{}. If the softening scales with the strength in this way, the fractions at the strength of CrCoNi rise to at least 93\% for the first dislocation and to 78--91\% for the second. The precise fractions are therefore model-dependent. The decomposition of Eq.~\eqref{eq:taumap} into a friction and a shifted random alloy is not. Neither is the direction of the correction: at both disorder strengths, a free pair gains less than a frozen one when SRO raises $\Geff$.

\subsection{Spacing-derived stacking-fault energies}

The spacing of a dislocation at rest is a reliable measure of changes of $\Geff$, but not of its absolute value. Changes between two states measured under the same protocol and averaged over many segments agree with $\Delta\Geff$ within 1.5~\mJ{} in most cases. Absolute values carry three corrections. These are a downward pinning bias of 3--15\%, a local scatter of 16--21\% at weak-beam resolution with a correlation length of about twice the spacing, and the history by which the dislocation came to rest. The bias and the scatter are similar in all SRO states and largely cancel in a comparison of two states. The history might not cancel. In our model a dislocation remembers the spacing it had when it was pinned, anywhere in the window of Eq.~\eqref{eq:window}, which at 0~K is wider than $\gamma_0$ itself. The memory is erased only when the friction approaches the pinning stress, close to back-glide. Real pinning at room temperature is weaker than our 0~K pinning~\cite{kawamura2021,li2022}, and the window and the bias shrink with it, but they do not vanish. Dislocations imaged in a microscope have not been unloaded from a known threshold, so an absolute SFE inferred from an arbitrary observed configuration might not be reliable. This supports the conclusion of Shih \textit{et al.}~\cite{shih2021} that solute pinning makes spacing-derived SFEs in concentrated alloys uncertain. It adds that the uncertainty comes mostly from history and local scatter, and that differences between states measured in the same way are more robust than absolute values.

\subsection{Aged CrCoNi}
\label{sec:crconi}

Zhang \textit{et al.}~\cite{zhang2020} found that aging raises the spacing-derived SFE of CrCoNi by $15\pm5$~\mJ{} and the yield strength by about 50~MPa, which is about 16~MPa in CRSS with a Taylor factor of 3.06. SRO also changes the misfit contribution to strength. For NiCoCr with SRO from Monte Carlo at 1000~K, Nag and Curtin~\cite{nag2024} predict that this contribution falls by 10~MPa in room-temperature CRSS. Up to about 26~MPa of SRO friction is therefore compatible with the measured increase.
This treats the whole increase as intragranular. In nanocrystalline CrCoNi, SRO also strengthens grain boundaries~\cite{yang2026chemical, cao2022local}, but that contribution scales with the fraction of interfaces, and any part of it in the samples of Ref.~\cite{zhang2020} would only lower the friction allowed here.
Our results add the softening term of Eq.~\eqref{eq:taumap}. If the measured change of the spacing-derived SFE equals $\Delta\Geff$, the CRSS changes by
\begin{equation}
\Delta\tau_c=\frac{\gD^{(1)}}{b}-s\,\Delta\Geff^{(1)},
\label{eq:dtau}
\end{equation}
where $s\le1.3$~MPa per \mJ{} is the softening slope of Sec.~\ref{sec:strength}. The most permissive case, $\Delta\Geff^{(1)}=10$~\mJ{} with $\Delta\tau_c=26$~MPa, then allows $\gD^{(1)}/b\le26+1.3\times10=39$~MPa, or $\gD^{(1)}\le9.8$~\mJ{}. By Eq.~\eqref{eq:shift} this requires $r\ge10/9.8+1/2\approx1.5$. Central values ($\Delta\Geff^{(1)}=15$~\mJ{}, $\Delta\tau_c=16$~MPa, $s=0.7$) require $r\approx2.7$. Both sources give $r=0.5$--0.9 (Table~\ref{tab:states}), and the light region in Fig.~\ref{fig:inputs}(b) contains none of the states. Conversely, a state with $r\le0.9$, that is, with $\Delta\Geff^{(1)}\le0.4\,\gD^{(1)}$, and with $\Delta\tau_c\le26$~MPa has $\gD^{(1)}\le7.6$~\mJ{}. It shifts the spacing of first dislocations by at most 3~\mJ{}. Second dislocations do not close the gap. With $\bar e_1^{(2)}-\gamma_0=0.7\,\Delta\gamma$ and $\gD^{(2)}\approx0.2\,\gD^{(1)}$, their shift is $(0.7r-0.1)\gD^{(1)}\lesssim4$~\mJ{}.

These bounds assume the coupled branch. The dislocations measured by Zhang \textit{et al.}\ were introduced by 6\% compression after the heat treatment~\cite{zhang2020}, so they had sheared the ordered planes, and their spacing reflects $\Geff$. If CrCoNi were on the decoupled branch, as the absolute first-principles energies suggest (Sec.~\ref{sec:inputs}), the argument would have to be redone. Glided dislocations would then have no equilibrium spacing, and Eq.~\eqref{eq:dtau} would be replaced by a gain of $2(1-r)\gD^{(1)}/b$ over a random alloy on the same branch.
The companion molecular dynamics study~\cite{wu2026companion} finds the decoupled branch for every equiatomic SRO state it samples. It suggests that ageing then changes the yield stress little because quenched CrCoNi already carries order of this degree~\cite{han2024}.

Within the present strengthening model, the mean SRO energies predicted by first principles and by the pair model are therefore incompatible with the reported rise of the spacing-derived SFE combined with the measured strength increase. This conclusion is conditional. It uses the coupled branch, the link between the measured strength increase and the first-passage friction, the correction for the loss of misfit strengthening taken from Ref.~\cite{nag2024}, and the two sets of SRO energies considered here. It does not show that SRO in general cannot explain the observations. The DFT state that does shift the spacing by 20~\mJ{}, CH$_F$, carries a friction of 414~MPa, more than ten times the measured strength increase. It also sits at the back-glide threshold of unloaded dislocations at 0~K in our model, and beyond it for the weaker pinning of real CrCoNi. Within the model, differences in how the dislocations were brought to rest produce variations of the measured SFE of the right size. Outside the model, SRO acting on the misfit stresses~\cite{nag2024}, local order that differs from the averaged states used here, or an ordered state with $r\ge1.5$ are other candidates.

\subsection{Glide-plane softening}

The first dislocation on an ordered plane accounts for most of the DAPB energy, 83--85\% in both sources, and the second typically for a fifth of what the first does. The second dislocation is therefore weaker by most of the first one's friction, which is tens of MPa in the pair model and hundreds of MPa for the DFT states. Glide-plane softening of this kind localizes slip on planes that have already been sheared and favours planar slip and slip bands. Its size is set by the first-passage DAPB energy, the quantity that the strength increase constrains most directly. Our second-passage results use fault fluctuations redrawn independently of the first passage (Sec.~\ref{sec:fluct}). They capture the change of the mean energies between passages, which sets the softening, but not the correlations between the disorder seen by successive dislocations. In a chemically consistent plane, these correlations would tie the pinning of the second dislocation to the path of the first.

\section{Conclusions}

We have carried SRO energies of CrCoNi (computed from first-principles calculations and from pair-interaction Monte Carlo) into a depinning model of a dissociated dislocation. Within this model, SRO acts through two mean quantities: the energy of the DAPB that the dislocation creates, which gives a Fisher friction, and the effective SFE $\Geff$, which sets the spacing. The strength of every SRO state is that of the random alloy at $\Geff$ plus the friction. This holds on both sides of $\Geff=0$. For a negative effective SFE the leading partial runs off, the trailing partial alone sets the strength, and $\tau_c$ rises by $2/b$ per unit decrease of $\Geff$, about 8~MPa per \mJ{}. Athermal thresholds computed with free partials and the physical elastic kernel show that the random alloy weakens as its SFE rises. As a result, the CRSS of the first dislocation rises by only 81--99\% of the friction, less than for a rigid core. The second dislocation on a plane gains 55--75\% of a much smaller friction, so the plane softens once it has been sheared. These fractions depend on the pinning strength, and at the strength of CrCoNi they would be closer to one. Fault-energy fluctuations at their first-principles strength add about 20\% to the CRSS of the random alloy.

When dislocations are unloaded from their threshold, changes of the spacing-derived SFE track changes of $\Geff$, within 1.5~\mJ{} in most cases. The absolute value is biased downwards by 3--15\%, scatters locally by 16--21\% at weak-beam resolution and depends strongly on how the dislocation came to rest. Once the friction exceeds the pinning part of the threshold, unloaded dislocations glide back. For CrCoNi, within the present strengthening model and on the coupled branch, SRO states with the energetics considered here and with the measured strength increase change the spacing-derived SFE of first dislocations by at most about 3~\mJ{}, not 15. A rise of 15~\mJ{} would require the ribbon energy to rise by at least 1.5 times the first-passage DAPB energy, while both sources give 0.5--0.9.

\begin{acknowledgments}
M.J.A.\ acknowledges support from the Research Council of Finland (Grant No.\ 361245) and the Finnish Cultural Foundation. T.J.M.\ acknowledges support from the Research Council of Finland (Grant No.\ 130265). The authors acknowledge the computational resources provided by the Aalto University School of Science ``Science-IT'' project.
\end{acknowledgments}

\section*{Data availability}
The simulation code, which extends that of Ref.~\cite{alava2026internal}, is available from the corresponding author upon reasonable request.

\appendix

\section{Numerical methods}
\label{app:numerics}

\paragraph*{Elastic kernels.} The self-interaction of a partial is
\begin{equation}
\mathcal J[y](x)=\int ds\,\frac{C_s\,[y(x+s)-y(x)]}{(s^2+a_c^2)^{3/2}},
\label{eq:J}
\end{equation}
which couples two sites a distance $s$ apart along the line with the strength $C_s/(s^2+a_c^2)^{3/2}$. In Fourier space it gives the restoring stress of Eq.~\eqref{eq:Ks}. The two partials interact through the repulsion $A/W(x)$ and its nonlocal correction~\cite{alava2026internal}. Linearized about straight partials at the spacing $W_0$, the full coupling between partial 1 at $x$ and partial 2 at $x+s$ is $(A/2)/(s^2+W_0^2)^{3/2}$, or $A|q|K_1(|q|W_0)/W_0$ in Fourier space. We keep the local repulsion $A/W(x)$ at its full nonlinear form and add the remainder, $A[|q|K_1(|q|W_0)/W_0-1/W_0^2]$ acting on the displacement of the other partial, as the nonlocal correction. It is evaluated at $W_0$ throughout. The width enters the local repulsion with a lower bound $W\ge0.1W_0$ and, unlike in Ref.~\cite{alava2026internal}, without an upper bound. The upper bound $W\le W_0+40a$ used there would cap the restoring force at about $0.3\gamma_0/b_p$ for $W_0=100a$.

\paragraph*{No-passing.} The test below, which decides whether a configuration arrests or keeps moving, needs the dynamics to be monotone. A configuration that starts everywhere ahead of another must then stay ahead~\cite{middleton1992}. This holds when all couplings between distinct degrees of freedom are non-negative. The couplings along each line and between the partials at different sites are positive. The on-site coupling of the two partials, $A/W(x)^2$ from the local repulsion plus the on-site part of the nonlocal correction, turns negative where the fault is wider than $W_0$ by more than 0.3\% ($W_0=40a$) or 0.13\% ($W_0=100a$), which is common in pinned configurations. Strict no-passing is then not guaranteed. Ref.~\cite{alava2026internal} found, with the same kernel, thresholds independent of the initial state and ordered configurations staying ordered to within $3\times10^{-7}a$. The fault terms of Sec.~\ref{sec:model} depend only on the position of the partial they act on, so they do not change any coupling.

\paragraph*{Disorder.} The misfit stress is a two-component Gaussian field in the glide plane with the correlation tensor of the microelasticity model~\cite{geslin2021a,geslin2021b}, which has different longitudinal and transverse correlation functions. We generate it spectrally on the simulation grid, project it onto the two partial Burgers vectors to obtain $F_1$ and $F_2$, and normalize each realization to the variance $\Delta_0$. The fault fluctuations $\eta_1$ and $\eta_2$ are white noise filtered with a Gaussian in Fourier space, which gives the correlation $\exp(-d^2/2\xi^2)$, and are normalized in each realization to the variances $\Delta_1$ and $\Delta_2$. The mean internal force, $\mp(\Geff-\gamma_0)/b_p$ on the leading and trailing partial, and the fluctuations are added to the tabulated forces $F_1$ and $F_2$. All fields are periodic, with period $L$ along the line and $L_y$ in the glide direction. They are tabulated on a grid with $\Delta x=0.5a$ and $\Delta y=0.25a$ and interpolated linearly in $y$.

\paragraph*{Dynamics and thresholds.} The equations of motion are integrated with the explicit Euler method and a time step of 0.2 in model units. The Euler map preserves monotonicity when the time step times the largest diagonal derivative of the right-hand side is below one, and we evaluate this margin for every threshold, using the smallest width reached. At fixed stress, a configuration is relaxed until one of two things happens. Either the largest velocity falls below $10^{-6}$ and stays there for three of the slowest elastic relaxation times, $3/K_s(2\pi/L)$, and the configuration is pinned. Or every site of both partials has advanced by more than $L_y$. In the second case, periodicity and no-passing imply that the configuration stays ahead of a copy of its own past shifted by $L_y$, so it can never arrest~\cite{middleton1992,rosso2001}. No test time enters the decision. The threshold is then found by a binary search on the applied stress, with this test deciding each trial. Each trial starts from the last configuration found pinned, which no-passing allows. 
For the free pair, the search begins with the interval within $\pm15\%$ of the frozen threshold of the same realization and widens it if the threshold lies outside. For the frozen pair and the decoupled reference run, it begins with the interval from zero to $0.6\,C_s/a$, far above any threshold. For single partials and for the free pair at $W_0=155a$ and $310a$, it begins within $\pm15\%$ of a value close to the mean $\sigma_1$ of the decoupled reference runs. The starting interval affects only the number of trials, not the result.
The search stops when the interval is narrower than $10^{-3}$ of the stress, that is, 0.4--0.7~MPa. This is below the statistical errors of the paired differences in Table~\ref{tab:results}, which are 0.8--2.3~MPa. The pinned configuration at the lower end of the final interval is the critical configuration, the starting point of protocol P1. For the threshold of one partial on its own, the test asks only whether that partial arrests. A trial of the free pair at $W_0=155a$ or $310a$ in which the width exceeded $3W_0$ everywhere would have been stopped as a split. This never happened.

\paragraph*{Relaxation at rest.} At zero applied stress, $\sigma'=-\bar e_2/2b_p$ is negative, and a relaxation has two outcomes besides arrest. Back-glide is detected when every site of both partials has retreated by more than $L_y$, the mirror image of the depinning test. Separation of the partials, with the width exceeding $W_0+L_y$ everywhere, was monitored and never occurred.

\paragraph*{System size.} Before the simulations reported here, we ran test simulations with $L=512a$ and $1024a$ and 10~realizations each, for a subset of the states at $\Delta_0=0.0025$, to estimate the computational cost and to choose $L_y$. In them the roughness of the line grows from $5.2a$ to $11a$ between the two sizes, an effective exponent of about 1.1, consistent with Ref.~\cite{alava2026internal}. We therefore scale $L_y\propto L$, which keeps the extent of the line a fixed fraction of the disorder period and $W_0$ far from multiples of $L_y$. The results for $W_0=40a$ and $100a$ at $L=2048a$, with 50 realizations per point, required about 3500 simulations of 1--3~h each on one processor core. The size check of Sec.~\ref{sec:methods} used $L=4096a$ and $L_y=1056a$, with 20 realizations for the random alloy, the pair model at 700~K and DFT CH$_F$.

%

\end{document}